\documentclass[manuscript,nonacm]{acmart}
\usepackage{booktabs}
\usepackage{tabularx}
\usepackage{caption}
\usepackage{multirow}
\usepackage{enumitem}
\usepackage{subcaption}
\usepackage{graphicx}
\usepackage{longtable}
\usepackage{array}
\usepackage{ragged2e}

\definecolor{pidbg}{RGB}{243,238,232}
\newcommand{\pid}[1]{\,\colorbox{pidbg}{\normalfont\small #1}}

\AtBeginDocument{%
  }

\setcopyright{acmlicensed}
\copyrightyear{2027}
\acmYear{2027}
\acmDOI{XXXXXXX.XXXXXXX}
\acmConference[CHI '27]{CHI Conference on Human Factors in Computing Systems}{May 10--14, 2027}{Pittsburgh, PA, USA}
\acmISBN{978-1-4503-XXXX-X/2027/04}

\begin{document}
\raggedbottom

\begin{figure*}[t]
\centering
\includegraphics[width=\linewidth]{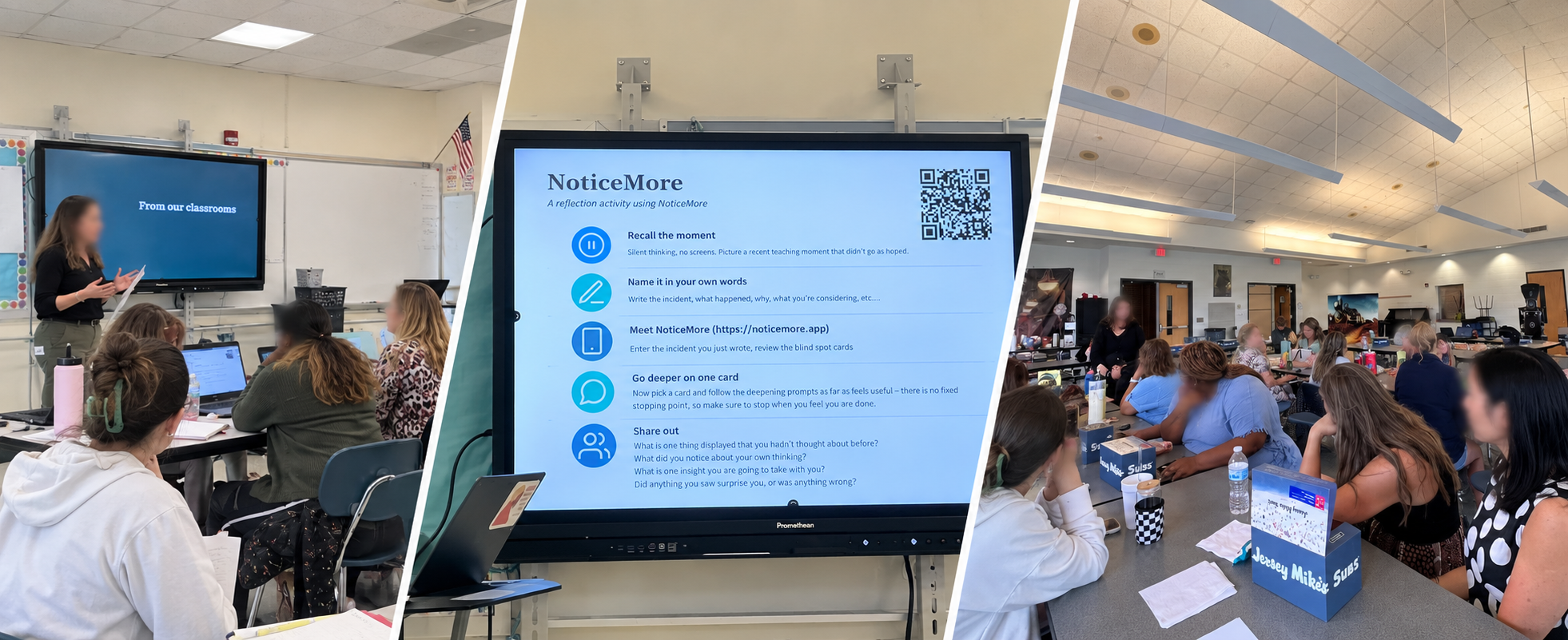}
\caption{NoticeMore in use during a teacher professional development workshop. Images edited to protect participant privacy.}
\end{figure*}

\title{NoticeMore: Human–GenAI Co-Reflection on Classroom Challenges and Teachers' Blind-Spots}
% \author{Anonymous Author(s)}
% \affiliation{%
%   \institution{Anonymous Institution}
%   \country{Anonymous Country}}

% \renewcommand{\shortauthors}{Anonymous et al.}
\author{Kexin Bella Yang}
\authornote{These authors contributed equally to this work.}
\affiliation{%
  \department{Graduate School of Education}
  \institution{University of Pennsylvania}
  \city{Philadelphia}
  \state{Pennsylvania}
  \country{United States}
}

\author{Jiayu Li}
\authornotemark[1]
\affiliation{%
  \department{Graduate School of Education}
  \institution{University of Pennsylvania}
  \city{Philadelphia}
  \state{Pennsylvania}
  \country{United States}
}

\author{Fasika Melese}
\affiliation{%
  \department{Learning, Teaching, and Literacies Division}
  \institution{University of Pennsylvania}
  \city{Philadelphia}
  \state{Pennsylvania}
  \country{United States}
}
\email{fasikaye@upenn.edu}

\author{Bita Akram}
\affiliation{%
  \institution{North Carolina State University}
  \city{Raleigh}
  \state{North Carolina}
  \country{United States}
}
\email{bakram@ncsu.edu}

\author{Tiffany Barnes}
\affiliation{%
  \department{Computer Science}
  \institution{North Carolina State University}
  \city{Raleigh}
  \state{North Carolina}
  \country{United States}
}
\email{tmbarnes@ncsu.edu}

\author{Shiyan Jiang}
\affiliation{%
  \institution{University of Pennsylvania}
  \city{Philadelphia}
  \state{Pennsylvania}
  \country{United States}
}

\renewcommand{\shortauthors}{Yang and Li et al.}

\begin{abstract}
Teachers' interpretations of classroom difficulties shape how they respond, yet their initial accounts may overlook relevant perspectives. We designed NoticeMore, a Human--GenAI co-reflection system that generates potential blind spots for teachers to evaluate and explore. In an exploratory study of 70 reflection sessions from 37 teachers, teachers rated 81.3\% of blind-spot cards as at least partially fitting and sometimes explored cards they considered only a partial fit. Evaluating fit itself became part of reflection: teachers compared generated perspectives with classroom experience, identified what the AI had missed, and reconsidered why challenges occurred and what they might try next. Teachers wanted support grounded in their students, disciplines, and classroom situations, while experienced teachers sometimes wanted less scaffolding and different roles in co-reflection. Our findings position AI-generated perspectives as objects teachers can examine, qualify, and build on while keeping their professional knowledge and judgment central.
\end{abstract}



\maketitle

\section{Introduction}

How teachers make sense of a classroom difficulty shapes what they do next. The same moment---students disengaging from an activity, for example---might be interpreted as a lack of interest, confusion about the task, or something else the teacher has not yet considered. Research on teachers' professional vision similarly emphasizes that teaching involves not only noticing significant classroom events, but interpreting them through professional knowledge \cite{Gamoran09}. Reflection creates an opportunity to revisit these interpretations: to ask why a difficulty arose, consider alternative explanations, and examine whether an initial account still holds \cite{Boud13}. HCI research has further characterized reflection as a process that can begin from a breakdown in experience and move through inquiry toward revised understanding, and has examined how technology can support these transitions \cite{Baumer15,Bentvelzen21b}. For tools that support teacher reflection, the challenge is therefore not simply to offer another interpretation, but to help teachers consider possibilities beyond their initial account while preserving their authority to judge what makes sense in their own classroom.

 Prior work has supported teacher reflection by helping teachers revisit classroom experience through captured evidence and learning analytics \cite{yang26,Ngoon24,prieto2020reflection}. Such approaches can reveal patterns that may be difficult to notice in the moment, but reflection remains anchored in what was captured from the classroom. GenAI creates a different opportunity: rather than only helping teachers see more in existing evidence, it can introduce alternative ways of interpreting why a classroom difficulty occurred. ExploreSelf, for example, shows how a large language model can generate directions for further exploration from a user's own account of a personal difficulty \cite{Song25}. Applied to teacher reflection, the same capability can surface angles that a teacher's initial interpretation did not cover. We refer to these system-proposed angles as \textit{potential blind spots}, whose applicability to a particular classroom remains for the teacher to judge. To explore how teachers engage with this form of reflective support, we designed NoticeMore, a Human--GenAI co-reflection system for classroom challenges. A teacher first describes a challenge and provides their own account of why it occurred. NoticeMore then generates blind-spot cards, asks the teacher to judge how well each card fits their situation, and guides them through structured reflection on one selected card toward identifying an action they might try in a future lesson. Throughout this process, GenAI offers interpretations for consideration, while the teacher evaluates them in light of their own classroom experience.

We conducted an exploratory study of 70 reflection sessions from 37 teachers, primarily teaching mathematics and STEM subjects at the elementary and secondary levels. Drawing on system interaction logs together with teachers' accounts of their experiences, we address three research questions:
\begin{itemize}
\item \textbf{RQ1.} What teaching challenges did teachers bring to NoticeMore, and how did they initially frame them?
\item \textbf{RQ2.} To what extent did teachers engage with and progress through NoticeMore's Human--GenAI co-reflection process?
\item \textbf{RQ3.} How did teachers experience NoticeMore-supported reflection, including its perceived value, limitations, and influence on their thinking and intended actions?
\end{itemize}

This study shows how teachers reconsidered their interpretations of classroom challenges over the course of Human--GenAI co-reflection with NoticeMore. For example, after exploring a blind-spot card, one teacher began to consider whether students' difficulties using AI might stem partly from the kinds of questions they were being asked, leading the teacher to plan deeper questions in future lessons. More broadly, evaluating generated perspectives could itself become part of reflection: teachers compared blind-spot cards against their classroom experience, considered what the AI had captured or missed, and sometimes found useful directions even when a card was not a complete fit.

Through the design and study of NoticeMore, this paper shows how AI-generated perspectives can become objects of reflection rather than answers to classroom challenges. Our findings highlight an opportunity for Human--GenAI co-reflection to broaden the interpretations teachers consider while keeping their situated classroom knowledge and professional judgment central to deciding what fits, what needs qualification, and what is worth exploring further.

\section{Related Work}
\subsection{Learning Analytics for Teacher Reflection}

Reflection enables teachers to revisit classroom experiences, examine assumptions, and develop interpretations that can inform future practice. Reflection has been conceptualized as a process involving breakdown, inquiry, and transformation \cite{Baumer15}. Technology can scaffold this process by helping users move between concrete experiences and more abstract interpretations \cite{Bentvelzen21b}, for example by enabling comparison, discovery, temporal perspective, and conversation around past experiences \cite{Bentvelzen22}. In classroom settings, \textit{learning analytics (LA)} can make aspects of teaching and learning that are difficult to notice or recall during instruction available for later inspection. For example, ClassInSight visualizes patterns in classroom discourse so that teachers can examine how participation and discussion unfolded rather than relying only on their recollection of the lesson \cite{Ngoon24}. TeamVision similarly brings together multimodal traces of team interaction to support post-session debriefing, allowing educators to revisit specific interaction patterns and interpret their pedagogical significance \cite{Echeverria25}. Reflecto takes a hypothesis-driven approach: teachers identify pedagogical expectations about their classrooms and inspect analytics to look for supporting or contradictory evidence. In classroom deployments, teachers used such evidence to confirm existing understandings, notice unexpected patterns, recall contextual information, and formulate new questions about their practice \cite{yang26}. \textbf{Across these systems, analytics supports reflection by turning classroom traces into evidence that teachers can compare with their expectations, memories, and professional knowledge.}

\textbf{What counts as useful evidence, however, differs across teachers and reflective goals.} Prior work examining teachers' reflection needs found that less experienced teachers placed greater emphasis on immediate concerns such as student disengagement, emotions, and classroom problems, whereas more experienced teachers more often sought information about teaching effectiveness, student learning, and patterns developing over time \cite{Falhs25}. Thus, the same classroom data may not be equally salient for different teachers: one teacher may want to understand why students became disengaged during a particular activity, while another may look across lessons for evidence of whether an instructional strategy is supporting learning. These differences suggest that reflective technologies need to accommodate \textbf{what teachers are trying to understand from classroom evidence}, rather than assuming a uniform set of analytics will support reflection equally well for all teachers.

Overall, existing LA systems primarily support reflection by making classroom evidence available for teachers to inspect, compare, and interpret. \textbf{While such evidence can reveal patterns that teachers may not have noticed, the interpretation of these patterns largely remains with teachers, leaving an opportunity for reflective systems to also introduce alternative perspectives for consideration.}

\subsection{GenAI as a Reflective Partner}

Generative AI introduces a new form of reflective support by not only presenting information, but also \textbf{generating questions, interpretations, and alternative framings in response to users' experiences}. Recent HCI systems illustrate several ways LLMs can scaffold this process. ExploreSelf dynamically adjusts its guidance based on users' expressed needs and progress, helping them examine personal challenges from different perspectives rather than prescribing solutions \cite{Song25}. Introspectus AI uses repeated, personalized dialogue grounded in users' experiences to encourage continued self-examination and development of new insights over time \cite{Li25}. Friction deliberately avoids directly rewriting users' work; instead, it helps users unpack feedback, identify underlying problems, and formulate their own revision plans, preserving the cognitive work involved in reflection \cite{Zhang25}. In teacher education, GenAI-supported collaborative reflection has similarly helped teachers articulate classroom concerns, consider alternative interpretations of teaching experiences, and then contextualize AI-generated perspectives through professional and peer discussion \cite{Arefian26}. More broadly, GenAI offers new opportunities to scaffold teacher professional reflection, but deeper critical reflection requires deliberate prompting and interaction design rather than unrestricted AI assistance \cite{Shenoy26}. \textbf{Together, these systems illustrate a shift from technologies that primarily surface information for reflection toward systems that can actively introduce perspectives for users to consider.}

However, \textbf{generating a perspective does not make it an appropriate interpretation of a user's experience}. AI has incomplete access to the contextual information through which people understand real-world situations. Holstein et al., for example, show that humans may possess task-relevant information unavailable to an AI, and that explicitly prompting users to consider such information can change how they integrate AI recommendations with their own judgments \cite{Holstein23}. This asymmetry is particularly consequential for teacher reflection: an AI may generate a plausible interpretation of a classroom incident without knowing students' histories, classroom relationships, instructional goals, or circumstances surrounding the event. Accordingly, AI-generated perspectives need to remain \textbf{objects for teacher judgment rather than conclusions about classroom practice}. Prior work further shows that how AI is integrated into a task can affect users' cognition, motivation, and sense of ownership \cite{Xu25}, while greater perceived human agency is associated with stronger reflective engagement with GenAI \cite{Essien26}. Appropriate trust similarly requires users to calibrate reliance on AI rather than either accepting its outputs uncritically or dismissing them wholesale \cite{Mehrotra24}.

Reflective AI systems can support this judgment by designing interaction around \textbf{evaluation and negotiation of AI contributions} \cite{Tankelevitch24Metacognition}. Human--AI Deliberation, for example, enables users to surface disagreements with AI, exchange reasons, and reconsider positions through iterative discussion, although this deeper engagement can increase cognitive effort \cite{Ma25}. Chen et al. further show that the form of intervention matters: passive AI feedback can preserve task continuity, whereas active prompts can more directly trigger reflection while introducing greater interruption \cite{Chen25}. More generally, human--AI interaction guidelines emphasize giving users opportunities to understand, correct, and dismiss AI outputs rather than treating system suggestions as final \cite{Amershi19}. \textbf{Together, these findings suggest that AI-generated perspectives should function as inputs to reflection rather than authoritative conclusions.} Reflective AI systems should therefore support users in examining whether, why, and how generated perspectives fit their experiences while preserving users' contextual judgment and interpretive authority.

\subsection{Evaluating AI-Supported Reflection}

Evaluating technology-supported reflection requires distinguishing surface-level reflective utterances from deep, meaningful reflective growth. Computational tools can identify reflective linguistic patterns in written texts \cite{BuckinghamShum17, Ullmann19, Wulff21}, yet pattern detection does not equate to reflective quality. Reflection depth and quality contribute more substantially to learning outcomes than reflective frequency alone \cite{Wu11}, yet assessing nuanced reflective growth remains methodologically challenging \cite{Boutet17}. HCI research has developed validated instruments to measure technology-mediated reflective support. The Technology-Supported Reflection Inventory (TSRI) differentiates individual reflective disposition from the actual reflective affordances provided by a technological system \cite{Bentvelzen21}. Interface design interventions, such as targeted reflective nudges, have also proven effective in improving deliberative reflection quality \cite{Yeo24}.

\textbf{GenAI-based reflection systems introduce an additional object of evaluation: the AI-generated reflective trigger itself.} Because GenAI can dynamically generate interpretations of users' experiences, these perspectives may vary in how well they correspond to the situations users actually experienced. A generated perspective may closely fit a teacher's classroom experience, partially fit but require contextual qualification, or fail to fit altogether. Importantly, disagreement with an AI-generated perspective does not necessarily indicate unsuccessful reflection: considering why a perspective does or does not fit may itself prompt teachers to articulate contextual knowledge, reconsider assumptions, or develop alternative interpretations. \textbf{Evaluating GenAI-supported reflection therefore requires examining not only AI output quality or eventual reflective outcomes, but also how users evaluate and negotiate AI-generated perspectives along the way.}

We therefore adopt a process-oriented view of GenAI-supported reflection:

\[
\text{AI-generated perspective}
\rightarrow
\text{perceived fit}
\rightarrow
\text{user negotiation}
\rightarrow
\text{reflective uptake}
\]

\section{NoticeMore System Design}
\label{sec:system}

\subsection{Design Goals}
\label{sec:design-goals}
Building on the prior work above, we designed NoticeMore as a human--GenAI co-reflection system in which teachers bring situated knowledge of their classroom experiences, while GenAI introduces potentially overlooked perspectives for consideration. NoticeMore is designed to \textbf{broaden the interpretations available for reflection while preserving teachers' authority to determine what is meaningful in their own classroom contexts}. This design stance informed three goals.

\textbf{G1: Ground reflection in teachers' situated classroom experiences.}
Teacher reflection begins with experiences that are embedded in specific students, relationships, instructional goals, and classroom circumstances. NoticeMore therefore starts from a concrete incident or challenge that a teacher chooses to describe in their own words.

\textbf{G2: Broaden reflection by surfacing potentially overlooked perspectives.}
Teachers necessarily interpret complex classroom events through partial observations and existing expectations. Some aspects of students' reasoning or classroom dynamics may remain unobserved \cite{Gamoran09}, while prior beliefs can shape which explanations teachers find most salient or plausible \cite{Nickerson98}. NoticeMore therefore uses GenAI to generate \textit{potential blind-spot perspectives}: possible interpretations of a teacher-described incident that the teacher may not have previously considered. These perspectives are not intended to reveal a hidden ``ground truth'' about what occurred. Instead, they are designed to \textbf{expand the space of explanations that teachers can consider}, creating opportunities to examine assumptions, consider alternative accounts, and identify directions for further reflection \cite{Suh24Luminate,Yatani24Extraherics}.

\textbf{G3: Support teacher agency through evaluation and negotiation of AI-generated perspectives.}
Because GenAI has incomplete access to the situated knowledge teachers use to interpret classroom events, NoticeMore therefore treats blind-spot cards as \textbf{propositions for teachers to evaluate}. Following human-centered AI principles \cite{Amershi19}, the system is designed to preserve teachers' interpretive authority by allowing them to judge whether a generated perspective fits, qualify it with contextual knowledge, question or reject it, and selectively explore perspectives they find meaningful through further conversation \cite{Yang23PairUp,Lawrence24SharedControl}. Thus, NoticeMore aims to \textbf{support productive negotiation between AI-generated possibilities and teachers' professional judgment}.

\subsection{NoticeMore System Features}
\label{sec:system-overview}

\begin{figure*}[t]
\centering
\includegraphics[width=\linewidth]{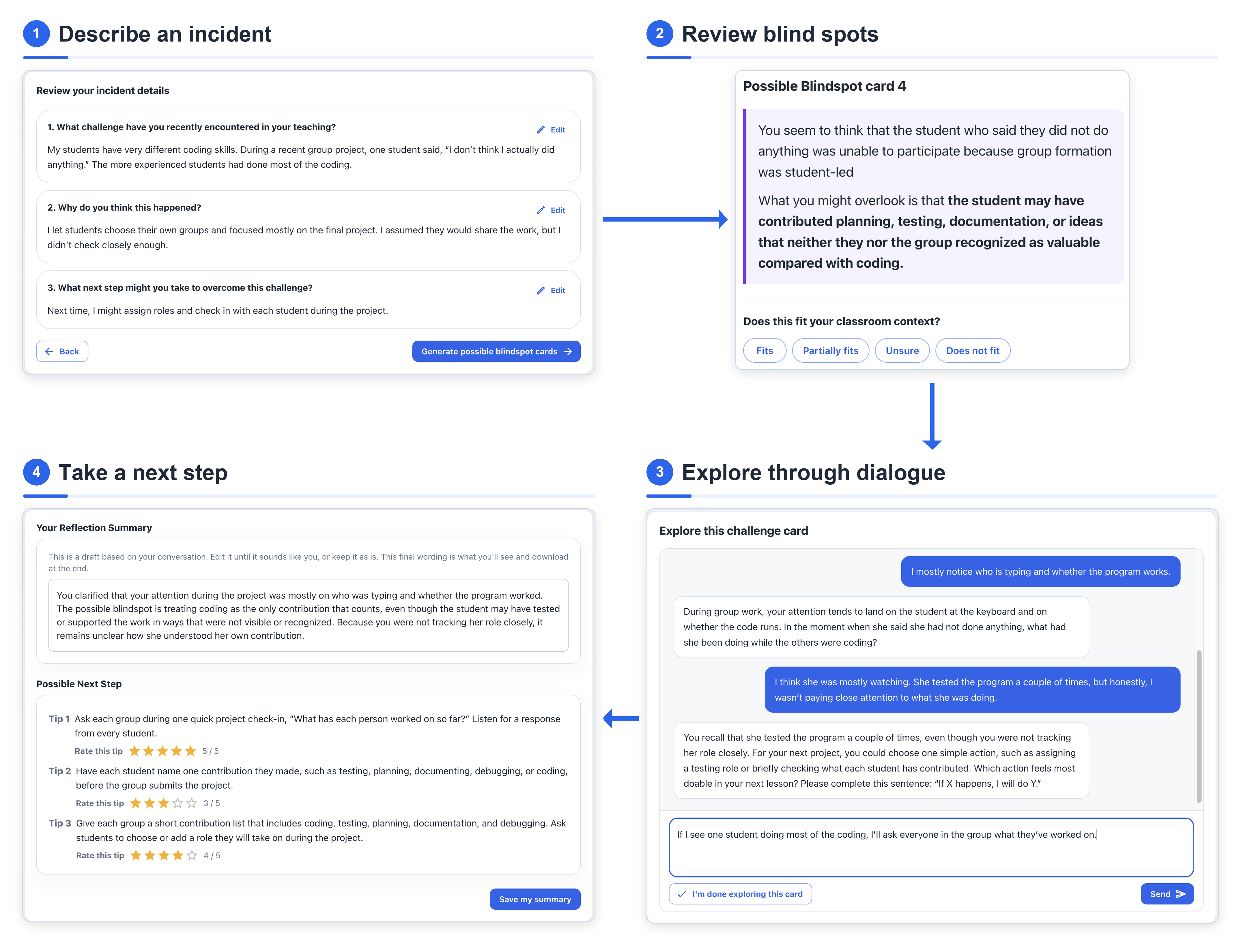}
\caption{Overview of the NoticeMore reflection workflow. (1) Teachers describe a classroom challenge, explain its possible cause, and propose a next step. (2) The system generates potential blind-spot cards for teachers to rate. (3) Teachers explore a selected card through dialogue. (4) An editable reflection summary and three suggested next steps.}
\label{fig:workflow}
\end{figure*}

NoticeMore is a web-based GenAI reflection system that guides teachers through a fixed sequence. Each step becomes available only after the preceding step is completed. Figure~\ref{fig:workflow} illustrates the overall workflow.

\textbf{Stage 1: Identifying potential blind spots.}
The teacher first provides brief context about the classroom situation and then responds to three open-ended questions about the challenge. Based on these responses, NoticeMore generates three to five blind-spot cards, each presenting a potentially overlooked perspective on the described situation. The teacher then evaluates how well each card fits their classroom experience.

\textbf{Stage 2: Exploring a blind spot through reflection.}
The second stage begins when the teacher selects a blind-spot card for further exploration. NoticeMore guides the teacher through a structured conversation consisting of four phases. The session concludes with a summary of the reflection and three suggested next steps, which the teacher can evaluate.

\subsubsection{Stage 1: From Teaching Context to Blind-Spot Cards}

\textit{Teaching Context Elicitation}

NoticeMore asks four questions about the subjects and grade bands they teach, how time is typically spent during class, and the kind of teacher they aspire to be (e.g., approachable, efficient, learner-centered).

\textit{Writing the Challenge Description}

Teachers then respond to three open-ended questions presented on separate screens: what challenge they have encountered in their teaching, why they think it occurred, and what they might do next. All three responses are collected as free text with no length limit. For the second and third questions, teachers may select an ``I am not sure yet'' option rather than requiring them to provide an explanation or next step they have not yet formed \cite{Boud13}.

\textit{Generating Blind-Spot Cards}

\begin{figure}[t]
\centering
\includegraphics[width=0.8\linewidth]{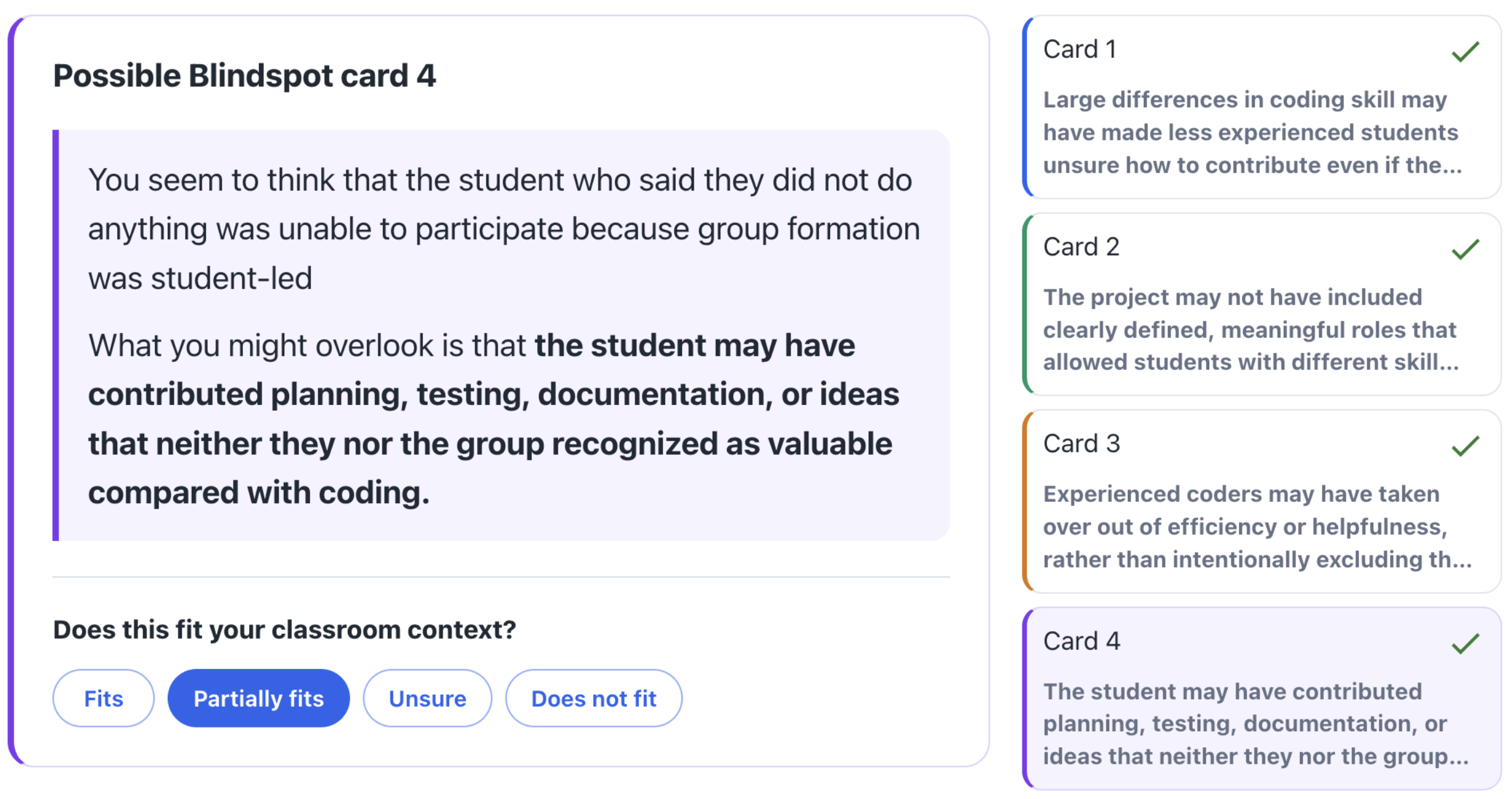}
\caption{The left panel displays the full content of the currently selected card and its fit-rating options. The right panel lists all generated cards, with checkmarks indicating completed ratings.}
\label{fig:cards}
\end{figure}

NoticeMore generates three to five blind-spot cards. Each card follows a fixed sentence template that first restates the teacher's interpretation of the challenge and its attributed cause, and then introduces a plausible possibility the teacher may have overlooked. Only the proposed alternative is shown in bold (Figure~\ref{fig:cards}).

For each generation request, NoticeMore makes a single model call that produces all cards. The prompt includes only the first two incident responses---the teacher's description of the challenge and their explanation of why it occurred. The core generation prompt was as follows:

\begin{quote}\small
Generate 3 to 5 blind spots based on the teacher's two answers below. Each blind spot must be at most two sentences.

Each blind spot must use this exact sentence structure: ``You seem to think that \textless the interpretation the teacher is relying on\textgreater\ is because of \textless the cause they attribute it to\textgreater; what you might overlook is \textless the plausible overlooked possibility\textgreater.''

Fill each placeholder with concrete wording grounded in the teacher's two answers. Do not leave the angle-bracket placeholders in the output, and keep the semicolon before ``what you might overlook is'' so the two parts remain separable.
\end{quote}

\textit{Judging Fit.}
Each card must receive one of four judgments: \emph{Fits}, \emph{Partially fits}, \emph{Unsure}, or \emph{Does not fit}. When selecting \emph{Does not fit}, teachers are asked to briefly explain why, and the card is no longer available for further exploration. Cards receiving any of the other three judgments remain available.

\subsubsection{Stage 2: From Exploration to Action}
\label{sec:stage2}

\textit{The Explore Flow}

After selecting a blind-spot card, teachers enter the Explore flow, a structured conversation organized into four sequential phases: Notice, Concretize, Intention, and Feasible. Each phase has a specific conversational goal, and the system advances once that goal has been met. If the goal remains unmet after two teacher responses, the system automatically proceeds to the next phase. Throughout the conversation, the selected blind-spot card remains visible for reference. The model also receives the teacher's structured incident responses and relevant session context to ground its responses.

\begin{enumerate}[label=(\arabic*), leftmargin=*]
\item \textit{Notice.} The Notice phase invites teachers to articulate why the selected card caught their attention and what makes the proposed perspective worth exploring. The system begins with the fixed question, ``Why did you choose to explore this card?'' The teacher's response establishes the focus for the subsequent conversation.

\item \textit{Concretize.} Teachers are prompted to identify a particular teaching moment, student behavior, or lesson situation in which the proposed perspective might apply.

\item \textit{Intention.} Teachers identify an action that feels doable and formulate it as an implementation intention using the structure, ``If X happens, I will do Y.''\cite{Gollwitzer99ImplementationIntentions}

\item \textit{Feasible.} The Feasible phase further refines the planned response into an action that is sufficiently small and concrete to try in a future lesson. If the proposed action is already feasible, the system confirms it; otherwise, the conversation prompts the teacher to narrow it to a more manageable step.
\end{enumerate}

Throughout the Explore flow, teachers can introduce additional classroom context, reconsider their initial explanation of the challenge, or disagree with the proposed blind spot. Teachers may also end the exploration at any point by selecting ``I'm done exploring this card.'' If they do not end the conversation manually, the Explore flow concludes after the Feasible phase. NoticeMore then generates a reflection summary and three possible next-step suggestions.

\textit{Summary and Possible Next Steps}\label{sec:summary} At the end of an exploration, NoticeMore generates a reflection summary and three possible next-step suggestions. The completed Explore conversation serves as the primary input, while the selected blind-spot card and the teacher's earlier incident responses provide additional context. The teacher's previously stated aspired educator identity is also used to personalize one of the three suggestions.

The reflection summary synthesizes what emerged during the conversation, particularly how the proposed blind spot relates to the teacher's classroom experience. Rather than presenting the blind spot as an established explanation, the summary frames this connection as a possible interpretation grounded in the teacher's reflection.

Teachers then rate each of the three next-step suggestions on a five-point scale (Figure~\ref{fig:workflow}). The save control becomes available only after a reflection summary has been generated and all three suggestions have been rated. Saving the exploration returns the teacher to the card-selection interface, where they may choose another card to explore.

\textit{Reflection Trail}. After examining blind‑spot cards, teachers can revisit their teaching session via the Reflection Trail. This interface displays the teacher’s initial classroom challenge together with fit ratings for each generated card. Previously viewed cards are accessible again for reflection takeaways and suggested follow‑up actions. Teachers finish their reflection on this page and are able to export the reflection as a PDF file.

\subsection{Iterative Design Process}

\subsubsection{Prototyping and Pilot Procedure}
The prompt used in the deployed system emerged from three iterations during development. During development, we compared outputs from all three prompt designs through inspection of generated cards. Because the first two designs were tested using a locally hosted model, these comparisons were exploratory rather than a controlled evaluation.

The pilot involved three elementary school teachers who taught first-grade science, fourth-grade mathematics, and fifth-grade science. Each session lasted approximately one hour. During each session, teachers used NoticeMore to reflect on their teaching experiences while researchers observed their interactions with the system. Researchers also asked follow-up questions during the sessions to better understand how teachers interpreted and responded to different parts of the reflection process. Teachers' feedback was documented in researcher notes, with Zoom recordings providing an additional record of the sessions.

\subsubsection{Key Design Refinements}
\textit{From Constrained Prompting to a Single-Sentence Card.} The first design requested exactly four cards, with one card assigned to each of four predefined categories. It also required six fields per card and imposed multiple formatting constraints, including restrictions on length and sentence structure and the instruction, ``Do not use commas, semicolons, colons, or dashes in the challenge field.'' Server-side validation rejected outputs that violated these constraints and replaced them with fallback text. The second design removed the predefined categories and reduced the output to two to five cards with four fields each.

Two key observations prompted additional simplification efforts. For one, mandating one card per category might compel the model to produce alternative perspectives even when the teacher’s account only justified a limited set of reasonable viewpoints, yielding low‑value filler cards. For another, accumulating formatting constraints tended to prioritize formal adherence over the substantive quality of generated perspectives, with multiple output fields carrying largely redundant information. These findings align with existing research: output‑format restrictions can degrade content quality, subtle prompt‑design decisions may lead to unpredictable model responses, and high‑performing prompts are typically developed via iterative tuning instead of fully predefined initial specifications.

The final design therefore retains one central structural constraint: a sentence template that juxtaposes the teacher's existing interpretation with a plausible possibility they may have overlooked.

\section{Methods}\label{sec:method}

\subsection{{Participants and Data Collection}}
This study was reviewed and approved by our institution's Institutional Review Board (IRB). All study procedures, including participant recruitment and consent, were conducted in accordance with the approved protocol. Participants' data were de-identified prior to analysis, and participant IDs are used when reporting qualitative responses.
\subsubsection{Teacher Reflection Sessions}
We conducted three rounds of teacher reflection sessions using NoticeMore. The first round involved three elementary school teachers who taught first-grade science, fourth-grade mathematics, and fifth-grade science. During each session, a teacher used NoticeMore to reflect on their teaching experiences while two researchers observed their interactions with the system. Researchers also asked follow-up questions during the sessions to better understand how teachers interpreted and responded to different parts of the platform and their reflection process.

The second part of reflection sessions took place as part of a school district conference for teachers. In one hour session, 10 teachers were introduced the tool with the help from the teachers in the first session. They were given usernames to access the platform and go through the NoticeMore platform. After the session, teachers collectively gave suggestions for improvements based on their individual experience while two researchers took field notes.

The third round of reflection sessions took place as part of a summer professional development (PD) workshop. Twenty-four teachers participated in the workshop and used NoticeMore to reflect on their teaching experiences. Following the PD session, we conducted semi-structured interviews with six teachers who volunteered to participate. These teachers taught mathematics, STEM, computational thinking (CT), computer science (CS), and technology education across Grades 3--9.

\subsubsection{Semi-Structured Teacher Interviews} Following the professional development session, we conducted semi-structured interviews with six teachers who volunteered to participate. The interviews were designed to understand teachers' experiences with NoticeMore and their perceptions of its usefulness and potential to support changes in teaching practice. The interview protocol covered four main areas. First, we asked teachers about their overall experience with NoticeMore, including whether they liked the reflection experience and which aspects of the tool they found valuable. Second, we explored teachers' perceptions of the tool's usefulness, particularly whether the blind-spot cards and suggested tips helped them notice previously overlooked aspects of their classrooms or introduced new information or perspectives. We also asked what could make these forms of support more useful.

Third, we examined the potential connection between reflection and subsequent teaching action. Teachers were asked whether interacting with the blind-spot cards and tips made them want to change anything in their classroom practice, what those changes might be, and how NoticeMore could better support the translation of reflection into action. Finally, we invited teachers to suggest changes or new features that could improve NoticeMore. We also asked them to compare reflecting on past teaching challenges with anticipating possible future challenges to understand when they perceived this form of reflection as most useful. Because the interviews were semi-structured, researchers asked follow-up questions when appropriate to further elaborate teachers' responses and experiences.

\subsubsection{Post-Reflection Survey}
After engaging with NoticeMore, teachers completed a short post‑reflection survey to document their immediate impressions of the reflection process. The instrument comprised a five‑point scale assessing overall user experience with NoticeMore, along with four open‑ended prompts. Participants were asked whether blind‑spot cards and associated tips enabled them to identify previously unrecognized classroom elements or uncover new perspectives; what changes they observed in their own reasoning throughout the task; whether and how the reflection inspired adjustments to their classroom practice; and what revisions they would suggest for future tool releases. This survey generated concise written feedback regarding teachers’ perceived value of the reflection activity, cognitive shifts, planned instructional measures, and practical improvement proposals. Follow‑up semi‑structured interviews with a subset of participants further probed these dimensions.

\subsection{Data Analysis}\label{sec:method_data_analysis}
\subsubsection{Data Preparation and Analytic Sample}\label{sec:method_sample}
Of the 78 recorded sessions, seven were collected during pilot testing with an earlier version of NoticeMore that was subsequently revised before the study began. One additional session contained only the character ``1'' in each of the opening fields. We excluded these eight sessions from the analysis, leaving 70 sessions from 37 teachers. Of the 70 sessions, 52 contained teaching-challenge descriptions. We excluded two duplicate records from the RQ1 analysis, leaving 50 descriptions for qualitative coding. RQ2 used the interaction logs from these 70 sessions, with the denominator for each measure reported alongside the corresponding result.

\subsubsection{System Log Data}\label{sec:method_log}
\textit{Qualitative Coding of Challenge Descriptions.}
For RQ1, we qualitatively coded teachers' challenge descriptions to identify the types of teaching difficulties they described. Each description was read alongside the teacher's explanation and proposed next step to clarify its context. We refined the code definitions by merging codes that captured the same underlying difficulty. Each description received one code, with related codes grouped into broader themes.

\textit{Descriptive Analysis.}
We used descriptive statistics to summarize teachers' responses and their interactions recorded in the system logs. We treated teachers, sessions, cards, and explorations as separate units of analysis and stated the denominator for each result. Logged choices were summarized using counts and percentages, while numerical records were summarized using means or medians according to their distributions. 

\subsubsection{Interview Data Analysis}\label{sec:method_interview}
We analyzed seven individual interview transcripts and one focus-group transcript using inductive codebook thematic analysis \cite{Braun23ThematicAnalysis}. The transcripts were segmented into excerpts, with each excerpt allowed to receive multiple codes when applicable. Two researchers collaboratively developed and iteratively refined the coding scheme. They first discussed the emerging codes and their definitions, compared their interpretations of the data, and revised the codebook to clarify code boundaries and consolidate conceptually overlapping codes. The researchers then reviewed the coded data, cross-checked coding decisions, and discussed disagreements until consensus was reached. Related codes were subsequently organized into higher-level themes. The final coding scheme, including the themes, codes, and their definitions, is presented in Table~\ref{tab:interview_codebook}.

When reporting the prevalence of a code, a teacher was counted only once even when multiple excerpts from the same transcript were assigned to that code. Because individual speakers could not be reliably identified in the focus-group transcript, we treated the focus group as a single source and attribute quotations from it to individual focus-group participants without linking them across excerpts. We linked the seven individual interviews to the corresponding teachers' interaction logs using participant labels; the focus-group data were compared with the logs from the corresponding school.

\begingroup
\footnotesize
\setlength{\tabcolsep}{3pt}

\begin{longtable}{
    @{}
    p{0.21\columnwidth}
    p{0.29\columnwidth}
    p{0.43\columnwidth}
    @{}
}
\caption{Coding scheme for the teacher interviews and focus group. Representative quotations illustrate each code.}
\label{tab:interview_codebook}\\

\toprule
\textbf{Theme} & \textbf{Code} & \textbf{Representative Quote} \\
\midrule
\endfirsthead

\toprule
\textbf{Theme} & \textbf{Code} & \textbf{Representative Quote} \\
\midrule
\endhead

\bottomrule
\endfoot

\textbf{Theme 1: What Teachers Valued in NoticeMore's Reflection Process}
& The questions prompted teachers to reflect
& \textit{``Every time I'm clicking the card it gives me time to reflect. It gives me time to go back to my previous school year, what took place, and what could be done better.''} (P06) \\

\addlinespace

& Teachers valued the blind-spot cards most
& \textit{``I like the fact that it says you're looking for blind spots. That's its place for me: what is my blind spot?''} (P01) \\

\addlinespace

& Teachers valued the tips or reflection summary most
& \textit{``The tips actually fit more of what I was saying than the actual reflection did.''} (FG01) \\

\midrule

\textbf{Theme 2: How NoticeMore Supported Teachers' Reflection}
& The cards matched what was happening in teachers' classrooms
& \textit{``The blind spot actually pinpointed the areas that you may not even be focusing on, but it's actually a problem that could be settled by doing things differently.''} (P04) \\

\addlinespace

& The reflection helped teachers see things from their students' perspectives
& \textit{``I didn't see the entire picture from the students' perspective. So I like how it's giving us feedback.''} (P03) \\

\addlinespace

& The reflection helped teachers think differently about why a problem happened
& \textit{``My perspective on that has always been [that] you've put that roadblock up. Well, the blind spot on this was, maybe it's not necessarily that they've got that block up.''} (P01) \\

\addlinespace

& Teachers found the reflection helpful even when the cards were not
& \textit{``I was frustrated in the reflection tool that I was using. But the process of stopping and reflecting is very helpful.''} (P07) \\

\addlinespace

& Teachers wanted to use NoticeMore themselves and extend its use to others
& \textit{``If you give me that permission, I can share it to my other colleagues. They can also use that one, so we don't only see the class from our perspective.''} (P03) \\

\midrule

\textbf{Theme 3: How Teachers Interpreted and Rated Blind-Spot Cards}
& Teachers picked the closest card when none fully fit
& \textit{``It was just the best fit out of the options it gave me. I didn't think all of my options really went with the situation.''} (FG01) \\

\addlinespace

& Teachers rated cards as fitting to see the tips
& \textit{``I said partially fits even if it doesn't fit, because sometimes I really like the possible next steps it gives.''} (FG01) \\

\addlinespace

& Providing more detail helped teachers get better-fitting cards
& \textit{``I learned that I had to be really informative on the problem. [...] Doing that this time, it gave me better blind spots.''} (FG01) \\

\midrule

\textbf{Theme 4: Teachers' Intended Future Actions}
& Teachers planned to make the specific changes they reflected on
& \textit{``I'll be looking for short videos before I introduce any standard, and also look for careers. Maybe before I introduce the standard the students can explore these careers.''} (P02) \\

\addlinespace

& Teachers saw potential value but planned no specific changes
& \textit{``I'm thinking it'll be very useful. Can be very useful.''} (P04) \\

\addlinespace

& Teachers did not plan changes because they already used the practice or lacked time
& \textit{``To be honest, probably not, just because there's so many hundred things that I have to get done. This is my 20th year teaching, so a lot of this is conversations I've had with myself over and over again.''} (FG01) \\

\midrule

\textbf{Theme 5: Room for Improvement in NoticeMore}
& Teachers wanted support that better built on what they already knew or did
& \textit{``It didn't account for my responsibilities and my intellect, and the fact that I've been doing this for a long time. You can give certain advice to a beginning teacher.''} (P07) \\

\addlinespace

& Teachers wanted support that better reflected their specific teaching contexts
& \textit{``Make it subject specific. For example, you know that I'm a math teacher.''} (P03) \\

\addlinespace

& Teachers wanted more flexible and personalized support, similar to ChatGPT
& \textit{``We've already been using that search box for so long, it kind of knows about our teaching strategies---it learns us while we learn it, so it kind of takes in the background information.''} (FG01) \\

\addlinespace

& Teachers wanted a more streamlined and easier-to-follow interaction
& \textit{``A lot of the questions are so redundant to me. I don't have time for this. I know what it's doing---it's trying to narrow down to the root of the problem.''} (P01) \\

\midrule

\textbf{Theme 6: Design Implications for Future Reflection Tools}
& Teachers wanted to revisit and continue their reflections over time
& \textit{``If I have a record of how I answered those feedbacks in the past, I could pull them up and see if something has changed in terms of student engagement or student achievement.''} (P03) \\

\addlinespace

& Teachers wanted opportunities to connect with colleagues or mentors
& \textit{``One thing I would suggest to you is including the colleagues. [...] Don't be afraid to go outside of your discipline, go to people that might have some other information.''} (P07) \\

\addlinespace

& Teachers may want to take the role of advice giver rather than advice receiver
& \textit{``You could ask them, instead of telling them---what would you advise a young teacher in your situation? Flip it around. Change the role from receiving advice to giving advice.''} (P07) \\

\addlinespace

& Teachers wanted the option to reflect by speaking instead of typing
& \textit{``Offer the opportunity for users to talk to it, provide an audio option rather than typing.''} (P04) \\

\addlinespace

& Teachers wanted reflection to connect with ready-to-use classroom materials
& \textit{``Probably you can have this suggestion for your bell work, maybe, or for lesson development, maybe for exit ticket.''} (P03) \\

\end{longtable}

\endgroup

\subsubsection{Survey Data Analysis}
We analyzed the post-reflection survey responses descriptively. For the five-point experience rating, we examined the distribution of responses and calculated descriptive statistics. For the four open-ended questions, we reviewed teachers' written responses to identify recurring patterns in their perceptions of NoticeMore, including what they noticed through the reflection, how the activity influenced their thinking and intended future actions, and what they suggested for improving the tool. Because the open-ended survey questions closely paralleled topics examined in the interviews, we used these responses as complementary evidence rather than developing a separate coding scheme. We compared recurring patterns in the survey responses with the interview findings and used them to provide additional support, contrast, or context where relevant.

\section{RQ1 Results: How Teachers Framed Challenges Before Card Generation}\label{sec:result_rq1}

 Across the 50 sessions, the three opening responses contained a median of 35 words in total, and the challenge description itself contained a median of only 9.5 words. Sixteen challenge descriptions were five words or fewer, with some consisting only of short phrases such as \textit{``Classroom management''} \pid{P028} or \textit{``Students getting confused!''} \pid{P012} Yet, despite these concise challenge descriptions, teachers identified a possible cause in 47 of the 50 sessions and proposed a possible next step in 44. Thus, teachers generally entered the card-generation stage with concise but already developed interpretations of what was happening, why it might be happening, and what they might do next.

Across the 50 analyzed sessions, teachers' responses to ``What challenge have you recently encountered in your teaching?'' were grouped into ten codes and four themes. \textbf{Teachers most often framed their challenges around students' participation and progress.} Two-thirds of the sessions (33/50, 66\%) concerned either \emph{managing student attention and behavior} or \emph{supporting students who struggle to progress}. The remaining challenges involved \emph{navigating teaching contexts and constraints} (12/50, 24\%) or \emph{responding to students' use of AI} (5/50, 10\%).

\textit{Managing Student Attention and Behavior.}
This was the most common theme, appearing in 17 sessions (34\%). \textbf{Teachers described challenges both in sustaining students' attention and in managing behaviors that disrupted instruction.} Nine sessions involved students losing attention during instruction. As one teacher wrote, \textit{``I noticed that some students were not engaged, they doze off or were just kidding with others when I was lecturing or teaching.''} \pid{P001} Eight other sessions involved student behavior that disrupted instruction. One teacher, for example, described an incident in which \textit{``One student supposedly spit water on another which I did not see. The recipient lashed out with his hand and broke the first student's laptop screen when it hit the floor with a crash.''} \pid{P024}

\textit{Supporting Students Who Struggle to Progress.}
A similarly common theme concerned students having difficulty moving forward in their learning, appearing in 16 sessions (32\%). \textbf{Teachers described students' lack of progress in terms of missing prerequisite skills, misunderstandings of taught content, or students stopping trying.} Four sessions involved students lacking prerequisite skills needed for the current task, while six involved students misunderstanding previously taught content. For example, after using a hands-on activity to teach reinforcement learning, one teacher wrote that \textit{``students did not understand it.''} \pid{P009} Another six sessions concerned students who had stopped trying. One teacher emphasized that the challenge persisted despite multiple interventions: \textit{``After many parent, teacher, administration meetings, adjusting and differentiated lessons and assignments, and adding rewards to meeting goals, the student still had a `didn't want to try attitude.' ''} \pid{P008}

\textit{Navigating Teaching Contexts and Constraints.}
Twelve sessions (24\%) concerned contextual conditions surrounding teachers' work. \textbf{Rather than locating the challenge primarily in students' behavior or learning, these teachers described circumstances that shaped what they were able or expected to do.} These challenges included adapting to a new grade, course, or technology; teaching students with differing skill levels; covering planned content within limited class time; and working with limited materials, funding, or guidance. One teacher, for example, described the challenge simply as \textit{``Moving to first grade from second grade.''} \pid{P003}

\textit{Responding to Students' Use of AI.}
The remaining five sessions (10\%) concerned students' use of AI in their schoolwork. \textbf{These teachers framed AI use as making it more difficult to assess what students themselves understood.} For example, one teacher described a project that was \textit{``completed very quickly''} and \textit{``included a number of AI written comments.''} \pid{P016}

\section{RQ2 Results: To what extent did teachers engage with and progress through NoticeMore’s co-reflection process?}\label{sec:result_rq2}
From our analysis of the log data, we found that \textbf{most reflection sessions progressed to blind-spot card generation}, and once cards were generated, teachers typically continued to explore them via chat. Of the 70 analyzed sessions, 52 (74.3\%) reached blind-spot card generation and 45 (64.3\%) proceeded to explore at least one card, resulting in 46 explorations in total. Among the 52 sessions in which cards were generated, 45 (86.5\%) continued to card exploration.
\subsection{How Teachers Interpreted and Rated Blind-Spot Cards}

\textbf{Teachers judged most generated blind-spot cards as relevant to their challenges}. Across the 52 sessions that reached card generation, NoticeMore generated 177 possible blind-spot cards, of which teachers rated 166. Among the rated cards, 73 (44.0\%) were marked as \textit{fits} and 62 (37.3\%) as \textit{partially fits}. Together, 135 cards (81.3\%) were judged to fit the teacher's challenge at least partially. By comparison, only 10 cards (6.0\%) were marked as \textit{does not fit}, while 21 (12.7\%) were marked as \textit{unsure}. \textbf{Every teacher rated at least one blind-spot cards to fit at least partially.} Of the 35 teachers who received cards, 34 rated at least one card; one teacher left the session without rating any. All 34 teachers who provided ratings identified at least one card as either \textit{fits} or \textit{partially fits}, and 28 (82.4\%) rated at least one card as \textit{fits}.

From the interview, we found that teachers actively evaluated the generated cards' relevance to the classroom situation. P01 described reviewing the cards individually---\textit{``does this fit? Yes it fits or no it doesn't''}---while also remaining open to reconsidering their own interpretation: \textit{``If I am [wrong], you can give me some insight into why I should be looking at this differently---I'm open to that.''} When no card fully captured the situation, teachers usuallyidentify the most relevant option to continue reflection. P01 described choosing \textit{``the closest fit,''} while a focus-group participant similarly selected \textit{``the best fit out of the options it gave me.''} One focus-group participant FG01 explained that the subsequent suggestions sometimes aligned better with their situation than the blind-spot card itself: \textit{``The tips actually fit more of what I was saying than the actual reflection did.''} They therefore sometimes selected \textit{``partially fits even if it doesn't fit''} in order to continue to the possible next steps, explaining that \textit{``the tips were good tips that I didn't think of.''} \textbf{Finally, teachers adapted their use of NoticeMore over time to elicit more relevant blind spots in their teaching.} One focus-group FG01 participant found that providing richer contextual information---including \textit{``A, B, C, D and the steps we have taken into what the problem is''}---\textit{``helped route the blind spot cards in a better way.''} They explained, \textit{``You had to be really informative with the problem, and that helped,''} and reported that doing so \textit{``gave me better blind spots.''} 

NoticeMore asked for a short reason before it closed a card rated \textit{does not fit}. Teachers sometimes used that reason to name a practice they already had in place, or to correct how the card had described their thinking. P021 received a card about unclear device-use expectations and answered, \textit{``We provide clear expectations throughout the year.''} P020's card said the teacher connected students' support needs with lower academic expectations; the teacher replied, \textit{``i dont want to lower academic expectations.''} Two of the ten reasons gave no explanation, including \textit{``Not sure''} \pid{P005}. The system stored every one of these responses, and none of them changed what it offered next.

\subsection{Exploring Blind Spots Through Chat}
The log data showed that teachers generally chose to explore cards they had already judged as relevant to their challenges. Teachers selected a card to explore in 46 of the 52 sessions that reached card generation (86.5\%). Of the 46 selected cards, 32 (69.6\%) had been rated as \textit{fits}, 12 (26.1\%) as \textit{partially fits}, and two (4.3\%) as \textit{unsure}. Teachers' recorded interactions in blind-spot cards were typically short. The median card exploration included one teacher message. In terms of which reflection phases teachers reached in the card exploration: 52.2\% of the explorations (N = 24) ended at \emph{Phase 1: Notice}, and 21.7\% ended at \emph{Phase 2: Concretize} (N=10). Only 1/4 of all explorations progressed to \emph{Phase 3: Intention} or \emph{Phase 4: Feasible}, the final two phases (see section~\ref{sec:stage2}). Among the 40 explorations with a recorded closing time, the median duration was 1.4 minutes (with the median of the full reflection session being 7.2 minutes). \textbf{From the interview, we learned that teachers' reflection occurred while reading, evaluating, and moving through the generated content}. P06, for example, explained that \textit{``every time I'm clicking the card it gives me time to reflect.''} P05 similarly described the process as having \textit{``forced me to think my methodology.''} Thus, reflective engagement may be captured more than the number of messages teachers typed or the phases they reached in the chat.

\subsection{Moving from Reflection to Future Action}

\textbf{Most explorations reached the stage where NoticeMore generated actionable tips for the teachers. Based on log data analysis, teachers generally rated the tips positively.} 76.1\% of the explorations (N = 35) reached the tip-rating screen. Of these 105 ratings teachers gave, teachers rated 60\% of the tips to be 5 out of 5, with the mean rating being 4.18 out of 5. Tips that helped teachers make their existing responses actionable received the highest mean rating ($M = 4.43$). Tips based on the selected blind spot received a mean rating of 4.03, while those informed by teachers' selected aspired educator identities received a mean rating of 4.09. The most highly rated tips therefore built directly on teachers' existing responses, while tips asking teachers to gather evidence to examine a proposed blind spot received comparatively lower ratings. \textbf{Teachers use the exploration stage of reflection to identify possible next steps, whether or not the blind-spot card itself was not a complete fit.} \textit{``The tips actually fit more of what I was saying than the actual reflection did''}(FG01).This account helps contextualize the positive tip ratings in the logs: partially fitting blind-spot cards could still provide a useful starting point for exploring suggestions that teachers found valuable.

\textbf{For some teachers, this reflection translated into concrete changes they intended to make in their future teaching.} P01, for example, planned to distinguish whether students struggling with coding had difficulty constructing code or applying it: \textit{``Is it the coding part, or is it not understanding what they're supposed to be doing with the code?''} They anticipated attending to this distinction during future lesson planning to \textit{``head that off before it ever happens.''} Similarly, P03 considered providing additional scaffolding by \textit{``break[ing] down the bigger concept into smaller chunks,''} while P02 planned to use short videos and career examples to give students greater ownership when introducing new mathematics standards. These accounts illustrate how reflection could lead teachers to formulate specific intended actions within their own instructional contexts. 

\textbf{Teachers envisioned returning to NoticeMore when future teaching challenges arose.} P02 became interested in further exploring AI for student engagement and differentiated instruction, while P04 saw value in using blind spots to develop a \textit{``better understanding [of] the overall picture of your situation.''} Teachers also envisioned returning to NoticeMore when new challenges emerged. P02 described drawing on its \textit{``options, suggestions, and some hints''} for challenges involving students or parents, while P11 saw it as \textit{``a really good tool to have''} for thinking through students' strengths, weaknesses, and struggles. Experienced teachers, however, viewed NoticeMore less as a replacement for their existing reflective practices and more as additional support for situations in which those practices were insufficient. One focus-group FG01 participant with 20 years of teaching experience explained that much of the reflection involved \textit{``conversations I've had with myself over and over again,''} and therefore anticipated turning to NoticeMore mainly for \textit{``a real particular situation''} they could not otherwise resolve. Another P04 similarly noted , \textit{``I constantly reflect, I just don't write it down.''} Practical demands also shaped this judgment, with one participant FG01 noting that there were \textit{``so many hundred things that I have to get done.''}

\section{RQ3: How Did Teachers Experience NoticeMore-Supported Reflection?}\label{sec:result_rq3}

Survey responses indicated generally positive experiences with NoticeMore. Of the 18 teachers who completed the post-reflection survey, 16 (88.9\%) rated their experience as 4 or 5 on a five-point scale ($M = 4.39$, $Md = 4.5$). Open-ended responses suggested that teachers valued NoticeMore for surfacing overlooked aspects of classroom situations and prompting reconsideration of their teaching. For example, one teacher recognized factors influencing student learning \textit{``beyond academic performance alone''} (P04), while another became more aware of how their \textit{``attitude and tone can affect the environment''} (P05). Teachers also noted opportunities for more personalized and streamlined support. We further examined these experiences through post-session interviews and focus-group discussions..

\subsection{Perceived Value of NoticeMore-Supported Reflection}
Teachers value different points in the reflection process:  some particularly valued the opportunity to pause or reconsider a problem, others emphasized the concrete guidance that helped move reflection toward possible next steps.

\subsubsection{Structured Interaction Created Space for Co-Reflection with AI}
\textbf{Teachers valued NoticeMore not only for what it generated, but also for creating a structured process that prompted them to pause and reflect on their teaching.} P06 described how, after NoticeMore followed up on a classroom struggle they had entered, \textit{`So I reflected again.''} As they continued interacting with the cards, this reflection became iterative: \textit{`Every time I'm clicking the card it gives me time to reflect. It gives me time to go back to my previous school year, what took place, and what could be done better.''} P05 similarly said that the interaction \textit{`kind of forced me to think about my own teaching methodology, both in terms of the content that I teach and how I teach it.''} FG01 distinguished this process from using AI primarily to obtain an answer: \textit{`I know AI is mostly like, oh, take this thing and then let me know what I'm going to do. But this is more thinking as you write it.''} Thus, teachers valued NoticeMore not only for the perspectives and suggestions it generated, but also for creating an opportunity to pause and reconsider their teaching. P07 illustrated this distinction particularly clearly. While some suggestions reflected practices the teacher already knew, P07 still emphasized the value of the reflection process itself: \textit{``the process of stopping and reflecting is very helpful.''}
\subsubsection{Blind Spots Broadened and Reframed Teachers' Thinking}
\textbf{Teachers particularly valued blind-spot cards when they brought perspectives beyond teachers' initial understanding of a classroom situation into consideration.} P01 described this role directly: \textit{`That's its place for me: what is my blind spot?''} and later emphasized, \textit{`It changes my perspective. That's the piece that I really do like about it.''} P03 described their teaching as learner-centered, yet recognized upon reflection, \textit{I'm only looking at it from my perspective. I didn't see the entire picture from the students' perspective.''} P11 similarly explained, \textit{`You might be looking at it from one angle when there are other angles that you need to also focus on. So it kind of fills that part in for me.''} Blind spots could broaden teachers' reflection beyond perspectives that were most salient in their initial framing, including by bringing students' perspectives more explicitly into consideration.

\textbf{Reflection with NoticeMore led teachers to reconsider why a classroom challenge was occurring.} For example, P01 initially attributed students' difficulty with coding largely to mindset: \textit{`You've put that roadblock up, because whether you think you can or you think you cannot, either way you're correct---it's a mindset.''} Through reflection, however, the teacher considered a different explanation: \textit{`Maybe it's not necessarily that they've got that block up. They just don't necessarily know how to apply it to the given situation.''} P03 similarly reconsidered students' continued struggle despite working in pairs or groups, asking, \textit{`Maybe there's something wrong with how I transmit all this information.''} This led them to consider additional scaffolding by \textit{`break[ing] down the bigger concept into smaller chunks.''} For P05, concern about students using LLMs prompted reflection on their own assessment design: \textit{`Perhaps my questions to students are so shallow, so on the surface level, that they can use an LLM to give me the answers---and that was my problem.''} The teacher consequently considered making their exercises \textit{`a level deeper.''} Across these cases, \textbf{reflection did more than add possible solutions to an unchanged problem framing: teachers reconsidered the locus of the challenge}, shifting from student mindset to knowledge application, from student grouping to instructional scaffolding, and from students' AI use to the depth of teachers' own questions asked.

\subsubsection{Reflection Supported Actionable Next Steps}
\textbf{Teachers also valued NoticeMore when reflection led toward actionable guidance that they could evaluate and adapt to their own classroom situations.} P04 appreciated that after describing \textit{`the facts of your situation,''} NoticeMore \textit{`gives you a suggestion that you can use to improve your situation,''} while still leaving the teacher to \textit{``see if it matches your situation, and then you decide if you're going to use it or what.''} This combination of guidance and teacher judgment was important in such human-AI co-reflection: suggestions could provide possible directions without determining what teachers should ultimately do. For some teachers, these later-stage outputs were particularly valuable parts of the reflection process. P06 directly identified \textit{`the tips part''} as their preferred component, while one focus-group FG01 participant reported that \textit{`after doing it a couple of times, the tips have been more helpful than the reflection part.''} Another teacher T04 valued the summary because \textit{`it kind of closed up some gaps,''} describing its suggestions as \textit{`totally doable, totally usable.''} 
\subsection{Perceived Limitations and Opportunities for Improvement}

\subsubsection{Adapting Support to Teachers' Expertise}
\textbf{Teachers differed in how much reflective scaffolding they needed, with experienced teachers sometimes finding that NoticeMore revisited questions or practices already familiar to them.} P01 compared some of the structured support to \textit{`training wheels versus riding the bike,''} explaining, \textit{`I don't necessarily need the training wheels.''} They also described some questions as redundant for \textit{`somebody like me who has played this game much longer than many others.''} P07 similarly felt that the system did not sufficiently account for \textit{`my responsibilities and my intellect, and the fact that I've been doing this for a long time,''} contrasting their own needs with advice that might be appropriate for a beginning teacher. A focus-group participant in their twentieth year of teaching likewise described much of the reflection as \textit{`conversations I've had with myself over and over again,''} while another noted that some suggestions were \textit{`stuff that we already do.''} At the same time, teachers explicitly saw greater potential for this level of scaffolding earlier in a teaching career: P01 described the tool as \textit{`great for people who are novice,''} and another participant reflected that they \textit{`definitely would have used that as a beginning teacher''} when they lacked accessible mentorship. Together, these accounts indicate that teachers' perceived need for structured reflective support varied with their prior experience and established reflective practices.

\subsubsection{Grounding Reflection in Specific Teaching Contexts}
\textbf{Teachers also wanted human-AI co-reflection to more closely reflect the particular disciplinary, student and situational contexts in which classroom challenges occurred.} P07 illustrated the importance of disciplinary context by recalling being assigned a mentor from a different field: \textit{`I'm an electrical engineer, I have a master's in computer science. A phys ed teacher is not going to handle things the same way that I do.''} They therefore suggested tailoring NoticeMore \textit{`to the discipline that people are practising,''} because \textit{`the answers are not going to be the same.''} Focus-group participants emphasized student and family contexts as well. FG01 felt that the generated suggestions were not sufficiently \textit{`taking into effect the population dynamics going on, the outside factors, non-school related,''} while another explained that apparent fatigue or anxiety could be connected to circumstances students experienced outside school. A participant FG01 consequently characterized some interpretations as \textit{``very label-ish rather than understanding circumstances.''} P03 similarly wanted subject-specific suggestions that translated into recognizable classroom practices, such as choice boards, quizzes, or Kahoot for mathematics teaching. These comments highlight the importance teachers placed on reflections being situated in the concrete circumstances surrounding a challenge rather than remaining at a general level.

\subsubsection{Allowing Teachers Greater Control over the Reflection Process}

\textbf{Beyond the content of the support, teachers wanted greater control over how they moved through the reflection process, including the ability to provide information more directly, skip unnecessary steps, and pursue useful directions more flexibly.} P01 asked whether they could describe a scenario \textit{`in one fell swoop''} as they would in Gemini and then move directly to possible interpretations. They similarly proposed being able to provide the full scenario and \textit{`skip all this other stuff''} rather than progressing through every prompt. After selecting a blind-spot card, P01 also questioned whether each subsequent question was necessary, describing this part as \textit{`the most redundant part.''} A focus-group FG01 participant similarly noted that, in some situations, they might prefer a more direct interaction: \textit{``Rather than me going through all these different steps, I might find it easier to just go to ChatGPT and say, hey, I'm having this problem with a student, what are some suggestions?''} Another participant described the interaction as \textit{`just a lot of words''}. Teachers also wanted greater room to continue exploring useful outputs; for example, one participant wondered whether the system could \textit{``allow people to explore more about the tips.''} These accounts indicate teachers seek greater control over reflection depth, pacing and direction.

\section{Discussion}\label{sec:discussion}
Across the log, interview, focus-group, and survey findings, we highlight four patterns that help explain how AI-generated perspectives became useful for teacher reflection.

\subsection{Study Findings: Human--GenAI Co-Reflection with NoticeMore}

\textit{Teachers could find value in a perspective without fully agreeing with it.}
Most blind-spot cards were rated \emph{fits} or \emph{partially fits} (81.3\%), but teachers also engaged in exploring blind-spot cards they found to be only partially fit or not fit. Of the 46 cards selected for exploration, 12 were rated \emph{partially fits} and two \emph{unsure}. One focus-group participant explained that ``the tips actually fit more of what I was saying than the actual reflection did,'' suggesting that partially fitting perspectives could still lead to useful reflection and possible actions. \textbf{Initial fit and the value of subsequent reflection were therefore related but not identical.} Extending work on appropriate trust \cite{Mehrotra24,Amershi19}, our findings show how users may view an AI contribution as incomplete while still finding it useful to think through.

\textit{Evaluating AI-generated perspectives could itself become reflective practice while preserving teachers' epistemic agency.}
Teachers actively compared blind-spot cards against their classroom experience. P01 characterized this process as asking, ``does this fit? Yes it fits or no it doesn't,'' while others described choosing the ``closest fit'' or ``best fit out of the options.'' \cite{Chen23HumanIntuition} When a card only partially fit, teachers sometimes articulated why: for example, explaining that a proposed support had already been tried or that the classroom issue differed from what the card inferred. One focus-group participant also learned that providing ``A, B, C, D and the steps we have taken into what the problem is'' produced ``better blind spots.'' \textbf{Judging fit could therefore become a reflective act itself: teachers positioned the AI's interpretation relative to their own experience, articulating what it captured, what it missed, and what additional context mattered.} Human--AI Deliberation similarly shows how disagreement can prompt users to examine competing human and AI positions \cite{Ma25}, while prior work highlights the informational asymmetry of human--AI collaboration, where people may hold task-relevant information unavailable to AI \cite{Holstein23}. In NoticeMore, this negotiation could begin during the evaluation of a perspective itself, with teachers exercising agency in deciding which perspectives deserved attention and how they should be interpreted \cite{Essien26}.

\textit{More observable conversation did not necessarily correspond to more reflection.}
Explore conversations were often brief, with a median of one teacher message. Yet teachers described reflection occurring beyond their typed responses. P06 explained that \textit{``every time I'm clicking the card it gives me time to reflect,''} while P05 said the process \textit{``forced me to think''} about their teaching methodology. \textbf{For interactive GenAI reflection, what users type may therefore provide an incomplete view of what they are considering.} Prior work has cautioned that observable reflective language does not necessarily establish reflective quality \cite{BuckinghamShum17,Ullmann19,Wulff21}. Our findings point to a related challenge: reflection may occur while users read, compare, evaluate, and select AI-generated content, leaving little textual trace. Although brief interactions cannot establish deep reflection, message count, duration, and progression through the interaction should therefore be interpreted cautiously as measures of reflective engagement.

\textit{Experienced teachers sometimes wanted a different role from the AI, rather than simply more reflective support.}
Some teachers valued the structured interaction as time to stop and think, whereas teachers with established reflective routines sometimes described it as ``training wheels'' or as ``conversations I've had with myself over and over again.'' One participant explained, ``I constantly reflect, I just don't write it down,'' and anticipated using NoticeMore mainly for ``a real particular situation'' they could not otherwise resolve. \textbf{The difference was not simply how much reflection teachers wanted, but what they wanted the AI to contribute to reflection they were already doing.} This extends prior findings that reflection needs vary with teaching experience \cite{Falhs25} and resonates with work emphasizing user control over GenAI-supported reflection \cite{Song25} and the effects of how AI is positioned within a task \cite{Xu25}. For those with established reflective routines, AI may be more useful as an additional perspective when their usual reflection reaches an impasse.

\subsection{Design Implications for Future Human--GenAI Teacher Reflection Tools}

\begin{figure}[t]
\centering
\includegraphics[width=\linewidth]{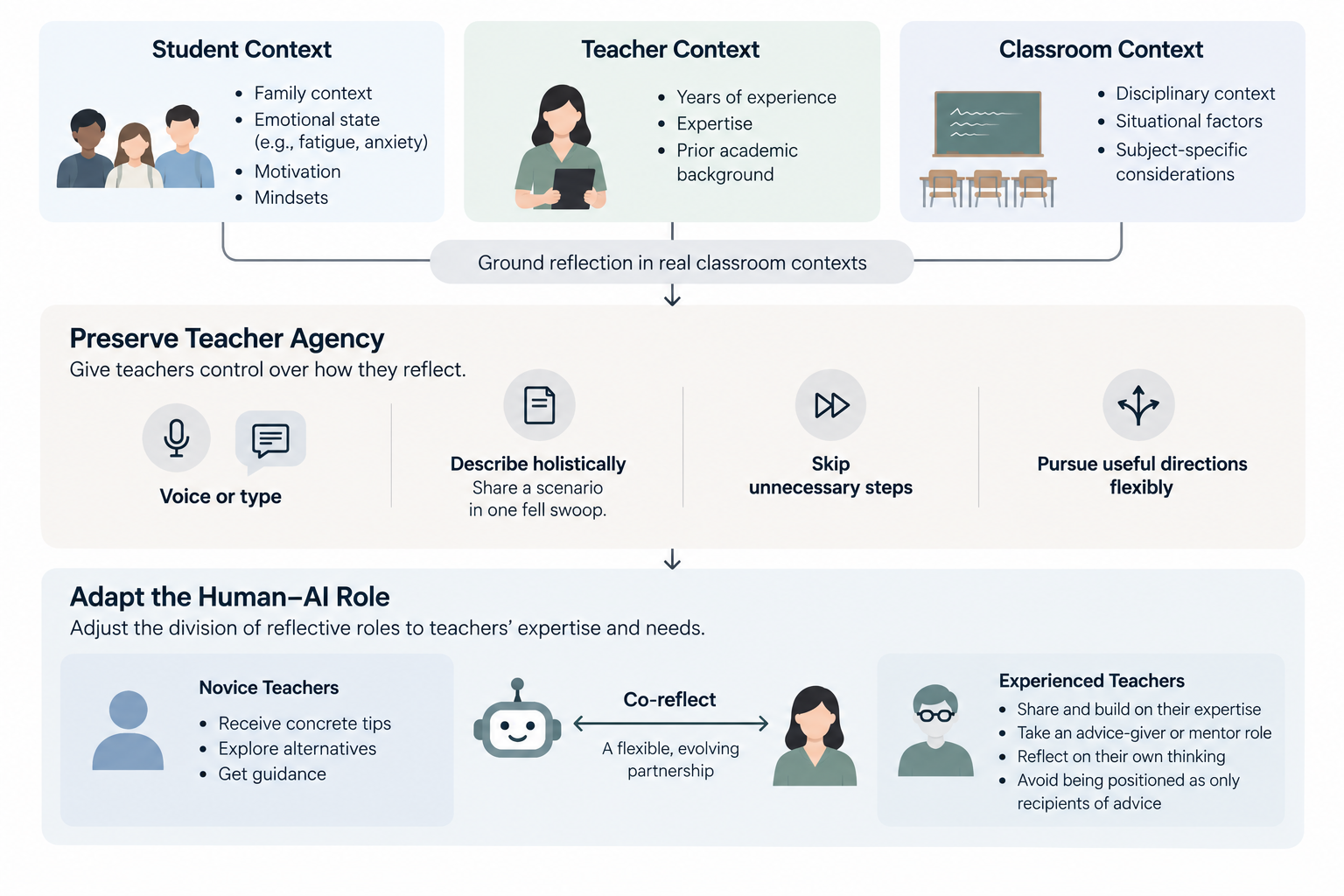}
\caption{Design directions for future Human--GenAI teacher reflection tools. Classroom context grounds reflection, while teacher agency guides how users engage with the system. The proposed human--AI roles adapt to teachers' expertise and support needs.}
\label{fig:design_framework}
\end{figure}

Drawing across these findings and teachers' suggestions, we identify three opportunities for designing future Human--GenAI teacher reflection tools: grounding reflection in the situated classroom context, adapting the interaction to teachers' expertise and interaction needs, and supporting reflection across time and into classroom practice. Together, these directions suggest that Human--GenAI reflection should account not only for what perspectives AI generates, but also for the context in which reflection occurs, the role teachers take in the interaction, and how reflection develops across classroom experiences. Figure~\ref{fig:design_framework} summarizes these design directions.

\subsubsection{Ground Reflection in the Situated Classroom Context}

\textbf{Human--GenAI reflection should account for the situated context in which classroom challenges occur.} Teachers wanted generated perspectives and suggestions to better reflect the particular students, subject areas, and circumstances surrounding a classroom incident. P03, for example, asked the system to \textit{``make it subject specific,''} explaining, \textit{``you know that I'm a math teacher.''} Across teachers' accounts, relevant context could include students' motivation, emotions, mindsets, and circumstances outside the classroom, as well as teachers' own disciplinary knowledge, prior experiences, and practices they had already tried. These factors shaped whether a generated perspective seemed plausible and whether a suggestion felt useful.

This points to a form of personalization that goes beyond generating more individually tailored advice. A classroom challenge is situated within relationships among students, teachers, disciplinary practices, and the circumstances of a particular incident. Future systems could therefore help teachers selectively bring these forms of context into reflection and use them to generate perspectives grounded in the situation being reconsidered. Importantly, teachers should retain control over which contextual information is relevant rather than having the system assume that all available information should shape its interpretation.

\subsubsection{Adapt Reflection to Teachers' Expertise and Interaction Needs}

\textbf{Human--GenAI reflection could adapt not only what the AI contributes, but also the role teachers occupy in the interaction.} NoticeMore already asks teachers why a card does not fit. Eight of the ten \emph{does not fit} explanations identified something the generated perspective had missed (Section~\ref{sec:result_rq2}), yet the current workflow does not use these explanations further. A future system could incorporate such corrections into a revised perspective and return it for further consideration. In this way, \textbf{a teacher's reason for rejecting or qualifying an AI perspective could become material for the next round of reflection rather than the end of the interaction}. Human--AI Deliberation similarly supports exchanges around partial disagreement rather than requiring wholesale acceptance or rejection \cite{Ma25}.

Additionally, teachers' preferred roles in human-AI co-reflection could also differ with their expertise. P07 proposed \textit{``flip[ping] it around''} for experienced teachers by asking what they would advise a younger teacher or how they had handled similar situations before. Rather than positioning GenAI as the primary source of advice, such an interaction could invite experienced teachers to articulate their own professional knowledge, and turning from \textbf{advice seeker} to \textbf{advice provider} in the co-reflection process.  Whereas prior work shows that teachers at different experience levels seek different information for reflection \cite{Falhs25}, our findings suggest adapting \emph{who contributes the expertise}: novice teachers may value more explicit perspectives and suggestions, while experienced teachers may prefer opportunities to critique, correct, or contribute advice themselves. This could keep teachers' expertise central while still using GenAI to support reconsideration.

Adaptation could also extend to \emph{how} teachers move through reflection. Teachers wanted to describe situations more directly, skip steps that felt unnecessary, pursue useful directions more flexibly, and, as P04 and T11 suggested, speak rather than type. These preferences caution against treating a fixed sequence of prompts as the reflection itself. Future systems could preserve reflective structure while allowing teachers greater control over how much context they provide, which perspectives they pursue, and how they respond \cite{Tankelevitch24Metacognition}. This complements systems such as ExploreSelf that give users control over the direction and guidance of reflection \cite{Song25}.

Finally, teacher expertise need not come only from the individual using the system. P07 emphasized building \textit{``a network of people that can help them with these challenging situations.''} Prior work similarly found that teachers used individual ChatGPT reflection as preparation for collaborative reflection with colleagues \cite{Arefian26}. Future systems could help teachers surface unresolved questions or prepare concise accounts to discuss with mentors and colleagues. \textbf{GenAI could thus support teachers in bringing their own and others' professional expertise into reflection rather than substituting for those sources of expertise.}

\subsubsection{Support Reflection Across Time and Into Classroom Practice}

\textbf{Human--GenAI reflection could extend beyond a single interaction by helping teachers revisit earlier interpretations in light of what subsequently happens in the classroom.} P02 wanted a record containing \textit{``all the questions, the suggestions, my response and their response,''} while P03 wanted to \textit{``recall some things that I wrote in the past''} and examine whether earlier suggestions had been implemented and whether \textit{``something has changed in terms of student engagement or student achievement.''} Focus-group participants similarly imagined NoticeMore functioning more like a journal over repeated use.

Prior GenAI systems such as Introspectus AI and ExploreSelf demonstrate opportunities for reflection across multiple interactions \cite{Li25,Song25}. For teachers, longitudinal support could connect an earlier interpretation to subsequent classroom experience: what the teacher thought was happening, what they tried, what happened afterward, and whether the original interpretation still seems plausible. Rather than automatically carrying prior conversations into new prompts, systems could allow teachers to decide what is retained, revise earlier interpretations, and control when they are resurfaced. \textbf{System memory could thereby become a resource for examining how teachers' interpretations and classroom experiences change over time, rather than merely additional context for personalized generation.}

Teachers also described opportunities to connect reflection to more actionable classroom practice. P03 suggested recognizable practices such as \textit{``bell work,''} an \textit{``exit ticket,''} or choice boards, while P05 envisioned adapting an existing exercise with an LLM. Prior work distinguishes exploring a challenge from later stages of taking steps toward change, which may require different forms of guidance \cite{Song25}. \textbf{For teachers, this transition might involve turning a reconsidered interpretation into a small classroom experiment, adapting an activity, or identifying something specific to observe in the next lesson.} Importantly, connecting reflection to practice need not turn reflection into another advice- or content-generation workflow. Future Human--GenAI reflection systems could therefore support an ongoing movement between \emph{classroom experience, reflection, possible action, observation, and reconsideration}.

\subsection{Limitations and Future Work}

A primary limitation is that we did not follow teachers beyond the reflection session to examine whether reflection translated into classroom action. Although teachers identified actions they might try, we do not know whether they implemented them or how subsequent experiences shaped their interpretations. Future longitudinal work could follow what teachers try, what happens, and how their interpretations evolve, while testing the reflection-to-action designs proposed above.
\section{Conclusion}
\label{sec:conclusion}
Through an exploratory study of 70 reflection sessions from 37 teachers using NoticeMore, this work investigated how teachers engage with AI-generated perspectives when reflecting on classroom difficulties. Teachers generally found the generated blind-spot cards relevant, but the value of reflection did not depend on simply accepting them. Teachers compared generated perspectives with their own classroom knowledge, reflected while reading and evaluating them, and could find useful directions even when a perspective was not a complete fit. For some teachers, considering an alternative perspective led them to reconsider why a classroom difficulty was occurring and identify concrete changes they intended to try. At the same time, teachers' responses surfaced contextual knowledge that the AI had missed, while experienced teachers sometimes wanted AI to play a less directive role within reflective practices they had already developed.
Through an exploratory study of 70 reflection sessions from 37 teachers using NoticeMore, this work investigated how teachers engage with AI-generated perspectives when reflecting on classroom difficulties. Teachers generally found the generated blind-spot cards relevant, but the value of reflection did not depend on simply accepting them. Teachers compared generated perspectives with their own classroom knowledge, reflected while reading and evaluating them, and could find useful directions even when a perspective was not a complete fit. For some teachers, considering an alternative perspective led them to reconsider why a classroom difficulty was occurring and identify concrete changes they intended to try. At the same time, teachers' responses surfaced contextual knowledge that the AI had missed, while experienced teachers sometimes wanted AI to play a less directive role within reflective practices they had already developed.

Together, these findings show how generated perspectives can help teachers move beyond an initial account of a classroom difficulty while keeping their own judgment central to the reflection. \textbf{Rather than treating AI-generated perspectives as answers to classroom challenges, Human--GenAI co-reflection can make them objects for teachers to examine, qualify, and build on.} Future systems can support this process by grounding reflection in situated classroom contexts, adapting to teachers' expertise and preferred roles, and connecting reflection across classroom experiences and into practice. In this way, GenAI can broaden what teachers consider without taking over the work of making sense of their classrooms.

\bibliographystyle{ACM-Reference-Format}
\bibliography{reference}
\end{document}